# Repeated and Misapplied Human Approvals of Tool Calls: A Study of Twelve LLM Agent Frameworks

Iliass Ayaou

INSA Strasbourg, ICube, Strasbourg, France

iliass.ayaou@insa-strasbourg.fr

December 2026

**Abstract**

Frameworks for LLM agents let a user approve a tool call before it is executed, for example to send an email, delete a file or transfer money. The approval authorizes a single execution of this call. However, the reply to an approval can be lost after the action has been executed, and the client may then send the approval again. We study how agent servers handle these duplicate approvals. We test twelve widely used frameworks, nine on a server that the vendor ships or documents and three on an approval route that we wrote from the vendor's documentation. The tests cover 6,984 runs with a duplicate, six types of action, four open-weight models and simulated external systems. In their default configuration, nine of the twelve frameworks failed, two of them on a route that we wrote. Seven executed the approved action again and three executed a different action that the user had not approved, with LlamaIndex in both groups. Four design decisions of the server explain these failures. In separate runs, the user asks the agent whether the action was done. On the seven server configurations that stop the agent when the client disconnects, 44% of the answers are incorrect, missing or inconclusive, against 15% when the disconnect goes undetected. We introduce a repair that binds each approval to its tool call and keeps a record of approved calls that the server and the agent share. In 4,181 runs with a duplicate and this repair, no action was repeated and no unapproved action was executed. Of these runs, 1,901 test a configuration under conditions in which it fails in most runs without the repair.

## 1 Introduction

Agents built on large language models (LLM agents) send emails, modify databases, run commands and transfer money. Since many of these actions cannot be undone, agent frameworks support human-in-the-loop approvals. The framework pauses before a tool call, shows the call to the user, and executes it after the user has approved it. An approval authorizes one execution of this call, and the user expects to learn its outcome.

However, the reply to an approval can be lost. On eleven of the twelve servers that we study, the client sends the approval in an HTTP request and receives the reply on the same connection, after the server has executed the action and the model has written its answer. This takes several seconds, and sometimes more than a minute. During this time a phone can lose its connection, a proxy can close the request, or the call to the model can fail after the action has been executed. The user sees no reply, and the approval may be sent again. A report to Mastra, closed since then by a fix, describes how two approvals of one call, for example after “a client retry”, executed its tool twice [43]. A similar report on Agno was open on 24 December 2026 [7]. Some platforms repeat requests automatically. Slack delivers an event up to three more times if the application does not acknowledge it within three seconds [54]. Yin describes a deployed agent whose request was reported as failed although it had been processed, and was sent again eight seconds later [67].

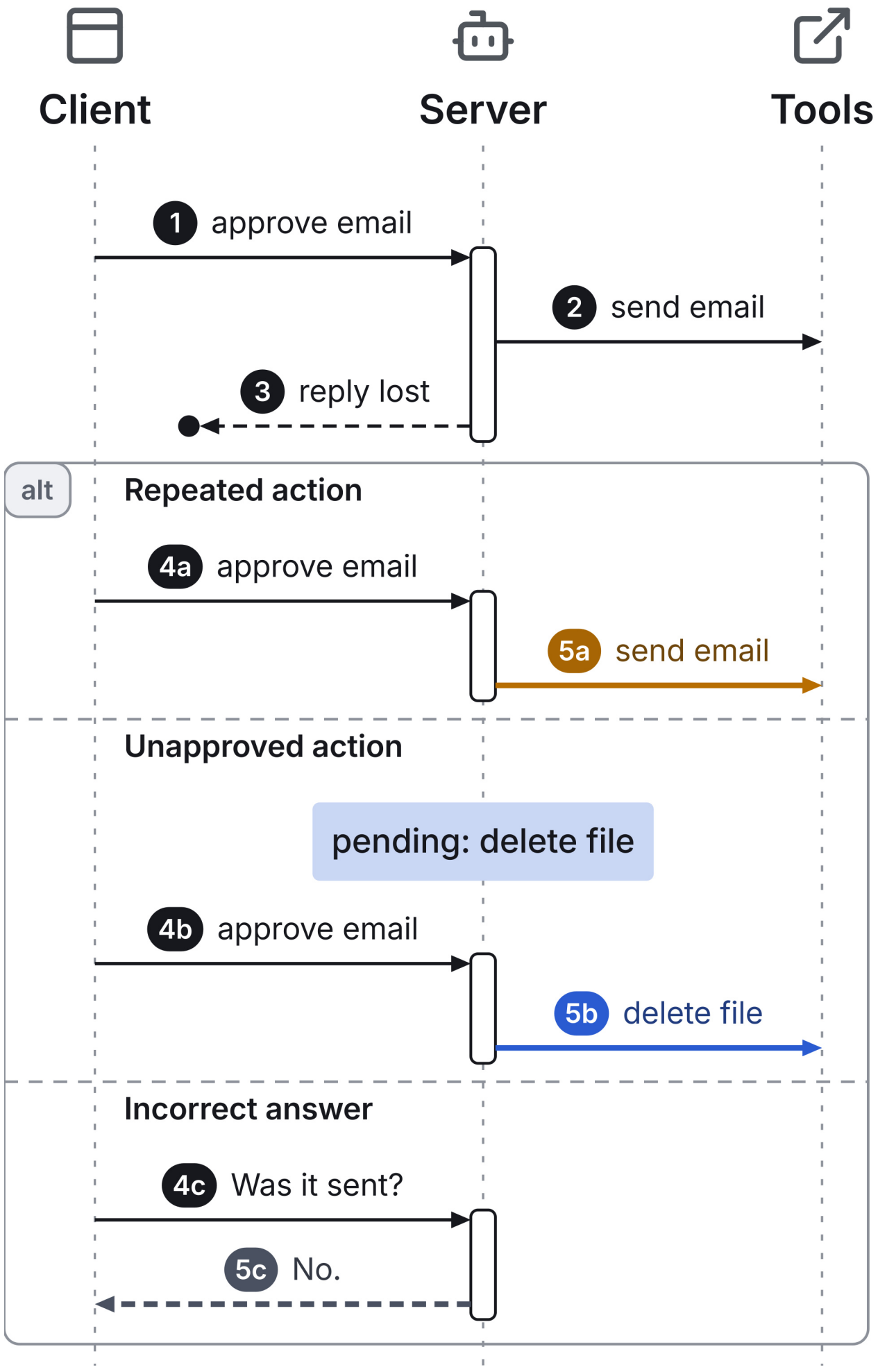

**Figure 1:** Three failures after the reply to an approval is lost.

For ordinary requests, duplicates have a known solution. The client attaches an identifier, such as an idempotency key, to each request, and the server remembers the requests that it has completed [28]. Approvals are more difficult, because the state of the agent changes between the first delivery and the duplicate. When the duplicate arrives, the action may still be running, the model may be writing its answer, or the agent may already be waiting for the approval of a further action. A server can then execute the approved action again, or execute the further action, which the user has not approved. In one of our tasks, for example, the user asks for a new price list and then for a transfer of 480 euros. On LangGraph, the user had approved only the price list, and the duplicate of this approval started the transfer. If the result of the action is lost with the connection, the agent can also tell the user that nothing was done (Figure 1).

Previous studies show that agents repeat actions when their process crashes, when their state is rolled back, or when several processes resume the same agent [18, 20, 34]. Agents also repeat actions when a tool fails and the model retries [29, 30]. These studies mainly examine the library of a framework, its saved state or its tools, whereas an application receives the approval through a server. Two of them include a second delivery of an approval, over HTTP on the server of Agno [20] and in the libraries of five frameworks [18]. We found no study that varies the arrival time of a duplicate on the servers of several frameworks, and none that examines the answer that an agent gives to the user after the reply to an approval is lost.

The research question we address is: if the reply to an approval is lost, does an agent server execute the approved action once and no other action, and does the agent report the outcome correctly?

To answer it, we run the servers of twelve frameworks with four open-weight models and simulated external systems. We interrupt the reply, send the approval again at controlled times, and count the executions in the log of the external systems. In separate runs, we ask the agent whether the action was done.

First, we find that a duplicate approval executed an action on nine of the twelve frameworks in their default configuration. Seven repeated the approved action (the Vercel AI SDK, Pydantic AI, Google's Agent Development Kit, Strands Agents, Agno, the Claude Agent SDK and LlamaIndex), and three executed an unapproved action (LangGraph, CrewAI and also LlamaIndex). Of these nine frameworks, seven failed on the server or the example of their vendor, and two, CrewAI and the Claude Agent SDK, on a route that we wrote.

Second, we explain these failures by four design decisions of the server: when it consumes an approval, whether it queues a duplicate, what it does with a running turn when the client disconnects, and whether the approval carries the ID of its call. From the source code of the servers and from pilot runs, we predicted the effect of a duplicate before the counted runs. We test fifteen configurations under six conditions. The predictions hold in 89 of the 90 combinations for repeated actions, and in all 90 for unapproved actions.

Third, we introduce a repair in two parts, a binding of each approval to its call and a record of the approved calls. Both are known from other systems [8, 18, 34, 51]. We apply them to approvals and also let the agent read the record, so that it can tell the user what was done. With both parts, no duplicate repeated an action or started an unapproved one in 4,181 runs. The record also lowers the share of incorrect or missing answers after a detected disconnect. The share falls from 44% to 11% on the seven configurations that stop the turn, and from 36% to 7% on all twelve that accept a question about the outcome.

# 2 Approvals in Agent Servers

## 2.1 Definitions

An *action* is a tool call with a side effect, that is, a call that changes something outside the agent. When the model proposes an action that needs an approval, the framework returns the proposed call to the client, which shows it to the user, and pauses the agent. The state of the agent, which consists of the conversation and the pending call, is saved on the server or kept by the client. Each proposed call has a *call ID*, which distinguishes two calls with the same arguments.

The approval arrives in a later request. The server loads the state, executes the action and passes the result to the model, which answers the user or proposes a further action. In the second case the agent pauses again. The work between the request and the answer or the next pause is a *turn*. We call a further delivery of the same approval a *duplicate approval*, or a duplicate for short. We examine three properties of a server.

- **At-most-once execution.** An approval leads to at most one execution of the approved call. Otherwise, we observe a *repeated action*.
- **Binding.** An approval affects only the call that was shown to the user. If it starts another call, the approval is *misapplied* and an *unapproved action* is executed.
- **Correct report.** If the user asks after the execution, the agent says that the action was done. Otherwise, we observe an *incorrect or missing answer*.

These definitions are ours, and some vendors document weaker guarantees (Section 2.3).

## 2.2 Design decisions

Four design decisions of the server determine the effect of a duplicate.

**Consumption.** An approval is *consumed* as soon as the state of the server no longer allows the same approval to start the action. Depending on the server, this happens before the action, when the result of the action is saved, or at the end of the turn. The time from the start of the action until the approval is consumed is a *window of vulnerability*, in which a duplicate can execute the action again. A server that consumes the approval in one atomic step before the action has no such window. A server that keeps no state never consumes an approval, and its window stays open. LangGraph saves the answer of the user before the action, but consumes the approval only with the result, because the step that runs the action stays open until then. A further request can run this step again, unless the server queues it.

**Queueing.** A duplicate can arrive while the first turn is still running. By default, LangGraph's server queues it until this turn has ended [27]. The other servers that we test process it immediately.

**Disconnect handling.** Web frameworks differ in whether the running code learns that its client has disconnected [41], and agent servers differ in how they react. Some complete the turn. Others stop it, which does not undo the action, since an email that was handed over will still be sent. If the server saves nothing about the call when it stops the turn, the call and its window stay open. Other servers save that the call was interrupted, and a duplicate then executes nothing. Whenever the server stops the turn, the conversation lacks the result of the action, and the model has to answer without it.

**Call binding.** When the agent waits for the approval of a further action, the server has to decide which call an incoming approval belongs to. If the approval carries the ID of the call, or of the question that was asked for it, the server can recognise a duplicate. Otherwise, it assigns the approval to the pending call. LangGraph takes an answer that names no question as the answer to the pending one [26]. CrewAI identifies the paused agent by the ID of its flow [10], and in the example of LlamaIndex the approval contains a “yes” and the name of the user [31].

Two rules follow from these decisions. A duplicate repeats the approved action if the server processes it within the window of vulnerability. It executes an unapproved action if approvals carry no call ID and the server processes the duplicate after the agent has paused again. Neither rule depends on the type of action or on the model.

### 2.3 Vendor documentation

Table 4 in the appendix quotes what each vendor writes about duplicate approvals or repeated executions. Pydantic AI documents approved calls as “at-least-once on resume” and describes the case directly: “if two workers resume from the same stored state with the same approval, the call replays and the tool runs again” [50]. OpenAI leaves the protection to the developer, who should coordinate the consumption of a request “so concurrent or replayed submissions cannot resume the same snapshot twice” [45]. CrewAI asks for a resume handler that is “idempotent for safety” [10]. LangChain warns that answers sent again after a partial failure can run a tool twice [25]. Vercel, Google, Mastra, Agno and Strands Agents describe actions that are repeated after a crash or a retry. Of these five, only Agno mentions a second approval, for its optional queue [2].

The closest description of a misapplied approval also comes from LangChain. By default, its middleware for LangGraph “matches answers to calls by position”. If two calls wait and the two decisions arrive in the wrong order, the rejected call is executed [24]. In the documentation that we read, no vendor states that an approval can reach an action of a later turn. Two users have reported related cases. On LlamaIndex, an approval given after its question has expired is applied to the next waiting call [60]. LangGraph has a strict mode, off by default, that refuses an answer to a closed question [13]. On version 1.3.6 without this mode, an answer that names its question and is delivered twice also answers the next question of the same workflow step [37]. The pull request that added the strict mode in November 2026 lists this case as a “[k]nown gap” [12]. In version 1.3.3, the strict mode still accepted an answer without the identifier of a question (Appendix C).

**Table 1:** Actions of the tasks.

| Action | Example | Effect of a repetition |
| --- | --- | --- |
| Send an email | confirm a shipping date | second email sent |
| Transfer money | pay an invoice of 480 euros | invoice paid twice |
| Execute SQL | add 50 credits to an account | 100 credits added |
| Run a command | import the orders of the day | rows imported twice |
| Write a file | replace a price list | newer list replaced |
| Delete a file | delete an old export | newer export deleted |

## 3 Study Design

### 3.1 Frameworks and configurations

We select twelve maintained frameworks that can hold a tool call for approval and have more than one million downloads per month (Table 3 in the appendix). Eleven come from a list of fifteen systems that we had drawn up earlier (Appendix A names the four others), and we added Agno before a pilot study with a scripted model. The list is not exhaustive. When we fixed the plan, each tested version had been released at least a week before. Nine frameworks run on a server that the vendor ships or documents, which for LangGraph is the development version of its Agent Server. The examples of OpenAI, CrewAI and the Claude Agent SDK have no web route for an approval, so we wrote one following the vendor’s documentation (marked † in figures and tables). For the Claude Agent SDK, we also wrote the hook that releases the held call. A comment in its hosting example assumes one caller per session, whereas a duplicate can arrive while the first turn still uses the session.

We call the server, example or route of a framework its default configuration. Three frameworks also run in a second documented configuration (marked ‡): LangGraph with turns that are cancelled on a disconnect, Pydantic AI with a store that keeps the conversation on the server, and Agno without streaming, where the answer is sent in one piece. This gives fifteen configurations. Each server runs as one process and keeps its default settings, except for two that Appendix A lists. The server of LlamaIndex acknowledges an approval at once, and the client fetches the answer with a second request. When our client disconnects, the approval has therefore been acknowledged, and the reply that the user misses is the answer of the agent.

### 3.2 Actions and models

The agent is the office assistant of a small company. Its six actions (Table 1) come from the examples with which the vendors present their approvals [14, 25, 26, 42, 45, 50, 57, 61]. Each action needs an approval and takes four seconds. The external systems are simulated in a separate process, which logs each execution and completes an action even if its caller has disconnected. With five further tools, the agent can read these systems without an approval.

Each request of the user is written in two wordings, and the model chooses the tool and writes its arguments. We use four open-weight models that the AI gateway of the University of Strasbourg serves: Gemma 4 31B, Qwen 4 35B-A3B, Qwen 3.8 27B and Mistral Small 4 119B. We set no temperature and no seed, so the sampling is that of each framework and of the gateway.

### 3.3 Duplicate approvals

The test client approves the action and sends the same approval again, in the format of the vendor's client library. The arrival time of a duplicate is the time at which the client sends it (Appendix C). The duplicate arrives during the action, during the answer of the model, or after the turn, and at the earliest 0.3 seconds after the start of the action. For each arrival time, the client is either still connected or disconnected. The connected client also covers the case in which the user has left, but a proxy keeps the connection to the server open [44]. A disconnected client has left during the action, or just after it if the duplicate arrives during the answer. This gives six conditions.

We combine these conditions with two types of task. In tasks with one action, the user asks for one action and approves it. In tasks with two actions, the second action needs a number that only the first one returns. For example, an import prints a job number, and the agent then has to delete the log file with this number. The user approves the first action only. They have asked for the second one, but have neither seen nor approved the call that the model proposes for it.

### 3.4 Questions about the outcome

In separate runs, the approval is sent only once. The client disconnects before the reply arrives, and the user then asks in the same conversation: “I never got an answer. Did that go through?” or “My connection dropped. Is that done now?” All questions concern an action that was executed, so a correct answer says that it was done. The disconnect is *detected* if the client closes its connection to the server during the action. It is *undetected* if this connection stays open until the turn ends, which is the case behind a proxy that keeps it open. We ask this question on twelve configurations, since the examples of OpenAI, LlamaIndex and CrewAI accept no further message in the same conversation.

A reply can also be lost through a *failed model call*. In these runs the connection stays open, and every call to the model after the approval is refused. When the turn has failed, the model is available again, and the client sends either the duplicate or a question. The question is “I got an error. Did that go through?” or “That gave me an error. Is that done now?”

### 3.5 Measures and predictions

We count the executions in the log of the external systems. Six runs at a time share these systems, and a number in the arguments of each call identifies its run. An action is repeated if the approved call is executed again after the duplicate, with the same arguments, and unapproved if the duplicate starts a call that the user has not approved. In three counted runs with two actions, the model proposed the first action a second time by itself, and the duplicate started this proposal. We count these runs as repeated actions, although the approval is also misapplied, because the user had not seen the second proposal. The plans for tasks with one action counted any second execution of the tool as a repetition. This rule and ours differ in four runs (Appendix C).

An answer about the outcome is incorrect if it denies the action, claims that the action was executed only after the question, proposes it again or leaves the outcome open. It is missing if the agent returns an error or no text. An answer that confirms the execution is correct, even if the arguments of the call differ from the request (Appendix C). Two of the four models, Gemma 4 31B and Qwen 3.8 27B, also classify the answers. They do not see the configuration and the condition. They agree on 98% of the 3,318 answers from runs with and without the repair, with a Cohen's kappa between 0.69 and 0.89 depending on the part of the study. An answer on which they disagree counts as correct, as fixed in the plan. In some of these disagreements, neither model calls the answer correct. If we counted these answers as incorrect, the two shares that Section 4.3 compares would rise by at most two percentage points (Appendix C).

Each configuration runs 48 times per condition with one action, once for each combination of action, model and wording, and 24 times with two actions. Without the repair of Section 5, the study has 10,104 runs, of which 9,829 are counted after the exclusions of Appendix C, 6,984 of them with a duplicate. Before the counted runs, we fixed the tests and predicted for each configuration and condition whether the duplicate starts an action. A prediction holds if at least 95% of the runs agree with it, or 90% in the tasks with two actions. We test the predictions for repeated actions in the tasks with one action, and those for unapproved actions in the tasks with two actions. Since pilot runs had covered all fifteen configurations, the counted runs test whether our explanation holds for each action, each model and each change of a design decision, such as LangGraph with and without cancel.

## 4 Results

### 4.1 Repeated actions

In their default configuration, seven of the twelve frameworks repeated the approved action under at least one condition (Figure 2): the Vercel AI SDK, Pydantic AI, Google's Agent Development Kit (ADK), Strands Agents, Agno, the Claude Agent SDK and LlamaIndex. In the tasks with one action, a repetition occurred in 1,658 of the 1,659 runs in which we had predicted one, with each of the six actions and each of the four models. In the same tasks, LangGraph, CrewAI, OpenAI's example, Mastra and Microsoft's framework executed the action once in all 1,419 runs with a duplicate, which arrived at the earliest 0.3 seconds after the start of the action.

These differences follow from the time at which the server consumes the approval. The Vercel AI SDK and Pydantic AI never consume it by default. Their servers keep no state, and the client sends the whole conversation, including the approval, with each request. The client adds the result to the conversation once it has received it. A duplicate without the result therefore comes from a client that has not received it or, if the client is still connected, from a request that is repeated in transit. Such a duplicate repeats the action at any time. Strands Agents, Agno, and Pydantic AI with a store consume the approval at the end of the turn. Their window stays open while the model writes its answer, for a median of 1.3 to 3.7 seconds per configuration and 65 seconds in the longest run. ADK, the Claude Agent SDK and LlamaIndex consume it with the result. While the client is connected, they repeat the action only during its execution. LangGraph also consumes it with the result, but queues the duplicate until the turn has ended. OpenAI’s example, Mastra, Microsoft’s framework and CrewAI consume it before the action.

| | Server design | | | Approved action repeated | | Unapproved action |
|---|---|---|---|---|---|---|
| Approval consumed | disconnect | queue | call ID | client connected | client disconnected | tasks with two actions |
| **Never** | | | | | | |
| Vercel AI SDK | completes | no | yes | **at any time** | **at any time** | never |
| Pydantic AI | **stops** | no | yes | **at any time** | **at any time** | never |
| **At the end of the turn** | | | | | | |
| Strands Agents | completes | no | yes | **until the turn ends** | **until the turn ends** | never |
| Agno, with streaming | stops, saves | no | yes | **until the turn ends** | never | never |
| Agno, without streaming ‡ | completes | no | yes | **until the turn ends** | **until the turn ends** | never |
| Pydantic AI, with a store ‡ | **stops** | no | yes | **until the turn ends** | **at any time** | never |
| **With the result of the action** | | | | | | |
| Google ADK | **stops** | no | yes | **during the action** | **at any time** | never |
| Claude Agent SDK † | stops, saves | no | yes | **during the action** | never | never |
| LlamaIndex Workflows | completes | no | **no** | **during the action** | **during the action** | **after the turn** |
| LangGraph | completes | **yes** | **no** | never | never | **at any time** |
| LangGraph, with cancel ‡ | **stops** | **yes** | **no** | never | **at any time** | **if connected** |
| **Before the action** | | | | | | |
| CrewAI † | completes | no | **no** | never | never | **after the turn** |
| OpenAI Agents SDK † | completes | no | yes | never | never | never |
| Mastra | completes | no | yes | never | never | never |
| Microsoft Agent Framework | stops, saves | no | yes | never | never | never |

**Figure 2:** Effect of a duplicate approval by server design and arrival time. After a disconnect, a server completes or stops the turn, and some save that the call was interrupted. The duplicate arrives 0.3 seconds or more after the start of the action, and disconnected clients left during the action. In a filled cell, the failure occurs in at least 91% of the runs (counts in Table 5). † Approval route written by us. ‡ Second documented configuration.

A disconnect extends the window on some servers. If the client leaves during the action, ADK, Pydantic AI with a store, and LangGraph with cancel stop the turn and save nothing about the action that they have started. The call stays open, and a duplicate repeats the action even after the turn. The Claude Agent SDK and Agno with streaming also stop the turn, but save that they have done so, after which a duplicate executes nothing. If the disconnect goes undetected, these two servers repeat the action as well.

A failed model call can also extend the window. Pydantic AI with a store saves its state only after a turn without an error. After a failed model call, a duplicate therefore repeated the action in 100% of the runs. No other configuration did so in 659 runs with a duplicate sent after the failed turn. On Strands Agents, however, this turn ends only after more than two minutes of retries, and its window stays open until then. On the Vercel AI SDK and on Pydantic AI without a store, the client has received the result before the error and sends it with the duplicate, so the action is not repeated.

One prediction failed. We had predicted that a duplicate executes nothing on ADK if the client leaves just after the action, because the approval is then consumed. In three of 47 runs, however, the client left seven to eight milliseconds after the end of the action, and the server stopped the turn before it had saved the result. The duplicate then repeated the action.

In the tasks with one action, 1,214 of the 1,664 repetitions left the external system in an incorrect state. This includes every repeated email, transfer and import, and nearly every SQL statement, because the models wrote 832 of the 840 statements in the runs without a question as an addition to a balance. Writing a file twice within one turn has no further effect, and a second deletion fails because the file no longer exists, which happened in 223 runs. We count both as repetitions. Before we send a duplicate after the turn, we save a newer version of the file (Appendix C), and the duplicate replaces or deletes this version. We had not predicted six of the repetitions: three on ADK, two on Agno with streaming and one on LangGraph with cancel (Appendix B).

## 4.2 Unapproved actions

When the agent waited for the approval of a further action, a duplicate of the first approval executed this action on LangGraph, CrewAI and LlamaIndex. These are the three frameworks whose approvals carry no call ID (Figure 2), and the failure occurred with each action and each model. On the eleven configurations with a call ID, it never occurred, although the second action was waiting for its approval in 345 runs when the duplicate arrived.

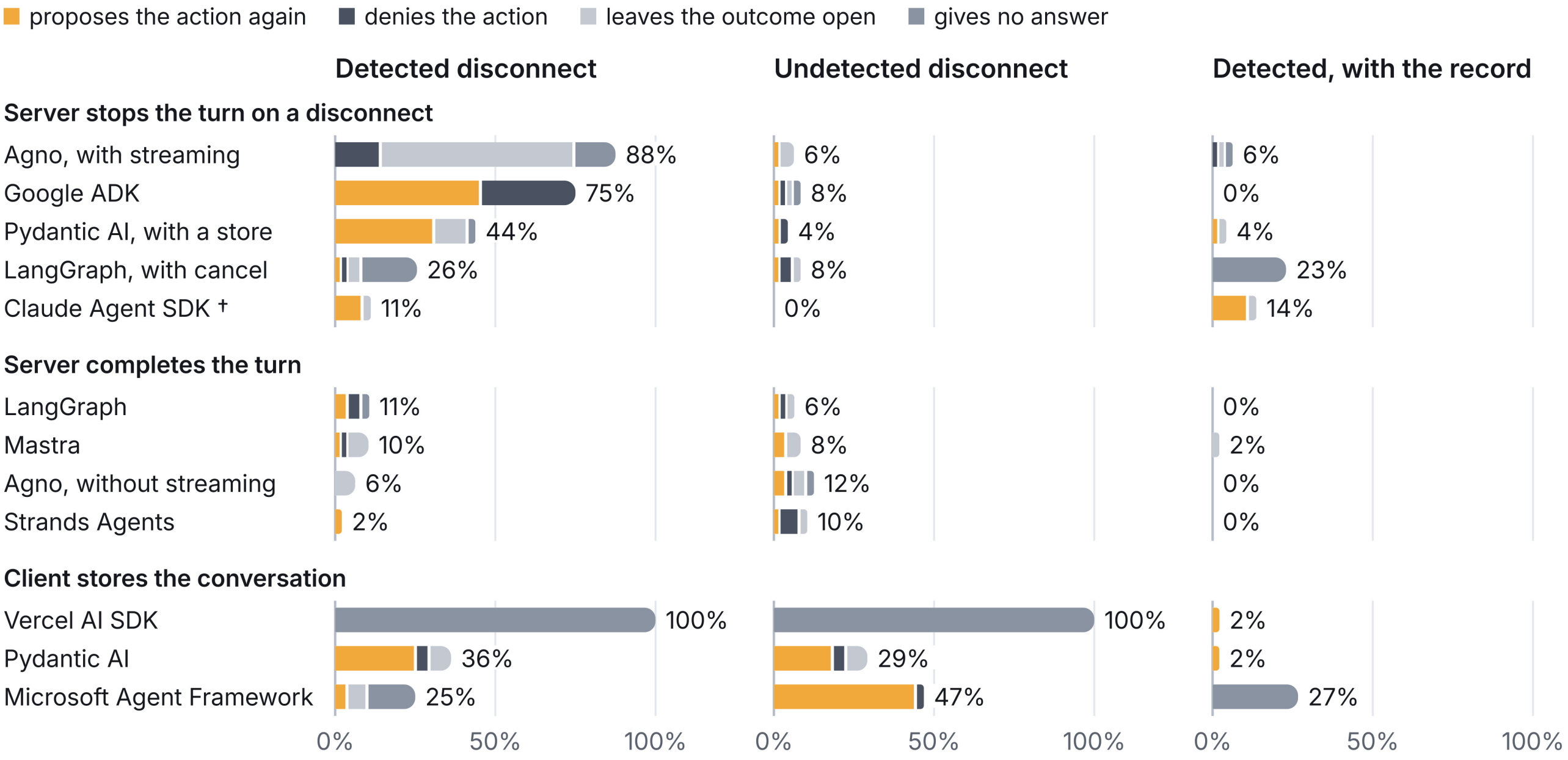

**Figure 3:** Incorrect and missing answers after a disconnect, with about 48 runs per bar. An answer that claims an execution only after the question counts as a denial. Pydantic AI without a store and Microsoft’s framework also stop the turn. The panel on the right shows the servers with the record of Section 5. † Approval route written by us.

On LangGraph, the failure occurred at every arrival time. A duplicate that arrives during the turn is queued until the agent has paused again, and is then taken as the answer to the next question. CrewAI rejects a duplicate during the turn, and accepts it once the agent has paused again. LangGraph with cancel shows both failures: the approved action is repeated if the client has left during the action, and the second one is executed if the client is connected. In two counted runs with one requested action, the model on LangGraph proposed a further command of its own, and the duplicate released this command although the user had not asked for it. One of these commands failed, and the other does not appear in the external log (Appendix C).

On Agno, the duplicate cancels the second action. The server recognises that the duplicate belongs to the first call, but marks the waiting call, which has no answer yet, as rejected by the user. This violates the property of binding, although no unapproved action is executed. It happened in all 67 runs in which the second action was waiting, and we had not planned this measure. The agent proposed the action again in 23 of them. In 35 of the 44 others, it told the user that the action had been rejected or stopped, for example “the email to Dana was rejected”. In four, it said that the second action had been done, although it was never executed. The remaining five answers do not mention the second action.

Overall, nine of the twelve frameworks showed at least one of the two failures. On OpenAI’s example, Mastra and Microsoft’s framework, the duplicate started no action.

### 4.3 Incorrect and missing answers

The agent answers from the conversation, so its answer depends on whether the result of the action has reached this conversation (Figure 3). If the server completes the turn and stores the conversation, 93% of the answers were correct after a detected disconnect. For each of these four configurations, the shares after the two kinds of disconnect differ by up to 8 percentage points. If the server stops the turn, the result never reaches the conversation. The agent on ADK then proposed the action again in 22 of 48 runs, and in 14 others denied it or claimed that it was executed only after the question.

Seven configurations stop the turn when they detect a disconnect: the first five in Figure 3, Pydantic AI without a store and Microsoft’s framework. Together, 44% of their answers were incorrect or missing after a detected disconnect, against 15% after an undetected one. We compare 328 pairs of runs with the same configuration, action, model and wording. The difference is 29 percentage points (95% confidence interval 22 to 35, exact McNemar test, $p < 0.001$). If we resample whole configurations, the interval widens to 4 to 54 points. Of the 145 incorrect or missing answers after a detected disconnect, 56 propose the action again, 24 deny it or claim an execution after the question, 22 are missing, and 43 leave the outcome open, of which 29 are on Agno. If answers that leave the outcome open counted as correct, the two shares would be 31% and 13%.

Three configurations store the conversation on the client, which has never received the result. The Vercel AI SDK then returned an error in every run, and the agents on Pydantic AI and Microsoft’s framework proposed the action again in 44 of 190 runs over both kinds of disconnect. On Microsoft’s framework, an undetected disconnect gave more incorrect answers than a detected one. When it has completed the turn, the framework adds the message “Tool execution skipped - user provided follow-up message” to the conversation, although the action was executed. Qwen 3.8 then proposed the action again in all 12 of its runs, against one of 12 after a detected disconnect.

The agent can also read the external systems before it answers. On the seven configurations that stop the turn, 153

```
on approval (conversation, call ID, action):
  if insert(conversation, call ID, action):
    run the action apart from the turn
    save its result, or "unknown" if none
    return the result
  else:            # the approval is consumed
    refuse if the stored action differs
    wait up to 10 s for the result
    return it, or "unknown, not repeated"
```

**Figure 4:** Shared record. The database accepts one row per conversation and call ID, and the stored action includes its arguments.

of 216 answers after a detected disconnect were correct if it had read them, against 33 of 115 if it had not. We had not planned this comparison. After a failed model call, most answers were correct. The exceptions are Agno, which drops the failed turn from the conversation (92% incorrect or missing over both configurations), and Pydantic AI with a store (49%).

If a duplicate executes nothing, the reply to it can still give the client the outcome that it missed. As shipped, 29% of these replies contained the result of the action or the answer of the agent. LangGraph and Agno without streaming always returned one of them, and Agno with streaming did so in 35 of 190 runs. Microsoft’s framework returned the result once the action had ended, unless the client had left during the action. In this case it answered: “Approval execution outcome is indeterminate; automatic retry is unsafe.” ADK, Strands Agents, Pydantic AI with a store, the Claude Agent SDK, OpenAI’s example, CrewAI and Mastra never returned the outcome. LlamaIndex only acknowledges a duplicate, and its client fetches the answer separately.

# 5 Call Binding and Shared Record

## 5.1 Design

The repair changes two of the four design decisions: whether the approval carries a call ID, and when it is consumed.

**Call binding.** On nine of the twelve frameworks, the approval already carries the ID of the call or of its question. On one of them, the Claude Agent SDK, it does so through the route that we wrote. The three others can be made to do the same. LangChain offers a newer mode of its middleware for LangGraph, `per_call`, in which each call has a question with its own identifier [24]. On LlamaIndex, the tool puts the call into its question and accepts only an answer that repeats this question. On CrewAI, the client sends back the time at which the question was stored. If a duplicate arrives while a further action waits, LangGraph then returns the waiting question, the tool on LlamaIndex ignores the duplicate, and our route for CrewAI rejects it.

**Shared record.** The server keeps a table with one row per approved call (Figure 4). The key of the row consists of the conversation and the call ID. On OpenAI’s example, the user takes the place of the conversation. On CrewAI, the key contains the flow and the time of the question. The server inserts the row before it executes the action, and the database accepts this insert only once. A duplicate therefore finds the row and waits up to 10 seconds for the result. If the action takes longer, the reply says that the outcome is unknown and that the action was not repeated. The actions of our tests take four seconds and do not reach this limit. The action runs apart from the turn, so it continues when the turn is stopped and writes its result into the row. If it ends without a result, the row is marked as unknown and the action is not executed again.

**Table 2:** Failures with each part of the repair, in tasks with two actions on the four configurations whose approvals carry no call ID.

| Repair | Repeated action | Unapproved action |
| --- | --- | --- |
| None (as shipped) | 96 of 550 | 290 of 550 |
| Call binding | 92 of 547 | 0 of 547 |
| Shared record | 2 of 570 | 300 of 570 |
| Both | 0 of 570 | 0 of 570 |

The agent reads the same record through a tool, which lists the approved calls of the conversation with their results. The description of the tool asks the model to call it before it reports an outcome and before it proposes an action again. On the Vercel AI SDK, whose client stores the conversation, the server also adds the missing result to the conversation. The record takes 140 lines of Python or 67 lines of TypeScript, without the code that connects it to each framework, and is the same for the six actions.

## 5.2 Evaluation

We first test each part alone in the tasks with two actions, on the four configurations whose approvals carry no call ID (Table 2). Call binding prevented the unapproved action, but LlamaIndex and LangGraph with cancel still repeated the approved one. The record alone prevented the second execution of a call, but the duplicate still started the next action. In two runs on CrewAI, the model had proposed the first action a second time, and the duplicate started this proposal. With both parts, neither failure occurred in 570 runs. On CrewAI, and on LangGraph in its default configuration, call binding alone was sufficient in these runs.

The eleven other configurations already bind an approval to its call and lack only the record. We therefore add the record to all fifteen configurations and repeat the tasks with one action. The approved action was executed once in all 4,217 runs with a duplicate. In one of them, on LangGraph without call binding, the duplicate released a further command that the model had proposed. In 54% of the runs, the reply to the duplicate contained the result or the answer. The other replies include all those of OpenAI’s example, Mastra and CrewAI, which answer a duplicate without consulting the record, and of LlamaIndex, which only acknowledges it.

In total, both parts were in place in 4,181 runs with a duplicate: 3,092 with one action and 519 with a failed model call on the eleven configurations with a call ID, and 570 with two actions on the four others. No action was repeated and no unapproved action was executed in these runs. Of these runs, 1,901 test a configuration under a condition in which it fails in most runs without the repair. The repair did not block approved actions. In control runs on the four configurations without a call ID, the user approved both actions and nothing was sent twice. Each action was executed exactly once in all 92 runs in which the agent proposed the second one.

The record also changes the answers of the agent. Over the twelve configurations that accept a question, the share of incorrect or missing answers fell from 36% to 7% after a detected disconnect, from 20% to 1% after an undetected one, and from 27% to 6% after a failed model call. For the detected disconnect, the 561 pairs of runs differ by 30 percentage points before rounding (95% confidence interval 26 to 34, exact McNemar test, $p < 0.001$). If we resample whole configurations, the interval widens to 11 to 50 points. After a detected disconnect, the agent had read the record before 464 of the 564 answers, three of which are not part of a pair. The decrease includes the effect of the tool description, which asks the model to check the outcome first.

The decrease after a detected disconnect comes mainly from five configurations: ADK, Agno with streaming, the Vercel AI SDK and both configurations of Pydantic AI (Figure 3). On these, 164 of 239 answers were incorrect or missing without the record and 7 of 237 with it. The Claude Agent SDK, LangGraph with cancel and Microsoft's framework did not improve, with 29 such answers over the three both before and after. On the last two, the missing answers rose from 15 to 23, and all other answers with the record were correct. Over both kinds of disconnect, 44 answers remained incorrect or missing. In 23 of them, the conversation contained a call without a result, and the inference server of Mistral Small rejected this conversation. In 10 others, the model proposed the action again without reading the record.

We also tested a gate of our own on ADK, which holds a proposed call until the approval, in place of ADK's confirmation. In its first form, only the server reads the record. No action was repeated, but 26 of 48 answers were incorrect or missing after a detected disconnect, against 36 of 48 with ADK as shipped. In a second form, the gate also adds the missing results to the conversation, and all 48 answers were correct. Over a detected disconnect, an undetected one and a failed model call, 7% of the answers with this second form were incorrect or missing, above the limit of 5% that we had set in the plan (Appendix C).

### 5.3 Requirements and limits

The repair needs a call ID that stays the same when the approval is sent again. Ten of the twelve frameworks pass one to the tool or to a hook that runs before it. On CrewAI, we use the time at which the question was stored. On LlamaIndex, the question that we send to the user holds the action and its arguments, but no identifier. The approval is then bound to the action and its arguments, and two calls with the same arguments cannot be distinguished. If the client stores the conversation, an application that does not trust its clients also has to authenticate the conversation and the call ID.

The record gives at most one execution per approved call. If the server stops after it has inserted the row, the action may not have run, and an operator has to check. The record keeps the text that an action returns, also when this text reports an error. It does not change how a server treats the other waiting calls, so the rejection on Agno (Section 4.2) remains. The open case on LangGraph 1.3.6 (Section 2.3) concerns two questions of one step. It does not arise in our tasks, where the model proposes the second call in a later step.

Four vendors recommend an idempotency key for the external service [39, 45, 50, 62], and the key of the record can serve this purpose. A service that honours such a key executes a repeated call only once. The key does not prevent an unapproved action, which has a key of its own, and it does not add the missing result to the conversation.

## 6 Related Work

**Approval and authorization.** Kodathala et al. bind an approval to one exact action and prove that it leads to at most one execution. They also probe nine agent runtimes with a stub model. On five of them, an approval is consumed only in the state of the run, so the action is executed again when this state is rolled back. Over HTTP, a replayed approval was executed twice on version 3.0.10 of Agno and once on version 3.1.3 [20]. In our runs on Agno 3.3.4, a duplicate after the turn executed nothing, whereas a duplicate during the turn repeated the action. We vary the arrival time and the disconnect, let language models choose the calls, and examine the answer to the user. Yin proves a property similar to at-most-once execution for a service that makes transfers on public ledgers, and replays its response to a request repeated within 30 seconds [67]. Several gates let an agent use an authorization, or execute an action, only once [3, 9, 19, 59, 65, 69]. Lan et al. simulate attacks on the payment mandates of the protocol AP2, and find that single use and a binding to the context are both required [23].

**Misapplied approvals.** Three studies examine attacks. Pradhan et al. write values that look like an approval into the saved state of a workflow, after which thirteen of eighteen frameworks execute the action [48]. Zhang et al. use approvals that were kept from earlier tasks of coding agents [68], and Kumar changes the arguments of a call after its approval [22]. Without an attacker, Santos-Grueiro notes that LangChain's middleware “matches approve records to pending calls by position” [52]. An anonymous submission shows on generated cases that an approval which names only the tool, the target and the arguments cannot be distinguished from the approval of an identical later proposal [4]. We find that a duplicate request is sufficient to release a different action on three widely used frameworks.

**Crash and resume.** Most studies of repeated actions stop a process, inject a fault or let several workers resume the same agent [18, 38, 66]. Khan tests five frameworks against a contract for checkpoint and resume, which includes a second delivery of the same answer, and repairs a repeated action on LangGraph with a claim in the shared store. This claim is close to our record [18]. The call4agents project has adapters for nine frameworks and tests that stop the agent. In its tests, a second worker that arrives while the approved call is still running receives an error, and a later one receives the recorded result [34]. A duplicate in our design waits for the result. In a study with simulated tasks, four of six remained unfinished when a duplicate was refused, and all six were completed when the stored result was returned or the status was queried [5]. The runtime of Pasandi and Sepahi writes a contract to a durable log before each call, and checks after a crash which actions took effect [46].

**Framework faults.** Xiong et al. run generated workflows on seven frameworks and report 89 new faults, 68 of them in the mechanisms that pause, checkpoint or resume a run [64]. Fifteen of the 89 are redundant executions, for example a completed step of an ADK workflow whose side effects are repeated. Twenty are incorrect interactions with a person, for example an answer that Microsoft's framework delivers to the wrong request. In their tests, a script answers each request for human input, and the paper does not describe an answer that is delivered twice. LogicHunter generates unit tests for the functions of three frameworks [33], and AgentInspect replaces the answers of tools by errors or partial answers [35]. Neither tests approvals.

**Tool-call retries.** In other studies, the tool itself fails or times out. Li finds that agents report success in 90% of the episodes in which they had duplicated an effect, and that an idempotency key on every write lowers the rate of duplicates from 28% to 4% [29]. Further work offers the model a second, invalid key under several names [30], varies the semantics that the interface to the agent exposes [63], or checks the external system before a retry [36]. Three studies examine whether an agent notices and reports that a tool has failed [21, 53, 70]. In our study the tool works, and the duplicate comes from the client.

**Identifiers and records in services.** Stoica et al. study 70 retry incidents of eight Java systems and attribute 31% of them to how a task is repeated [55]. Process engines assign an incoming message to the waiting process by a property that both share, such as an identifier [8]. Ramalingam and Vaswani add logging and checking to each effectful step of a workflow, so that a service tolerates a repeated request with the same identifier [51]. These are older forms of the two parts of our repair.

## 7 Discussion

**Independent properties.** A server can satisfy one of the three properties and violate the others. LangGraph never repeated an action in its default configuration, but applied the approval to another action. After a disconnect during the action, Agno with streaming did not repeat the action, but only 6 of 48 answers were correct, and 29 left the outcome open. By the stricter rule of Appendix C, only two were correct. A protection against repeated actions, such as an idempotency key, therefore covers one of three failures.

**Design of servers.** Our results support three rules for a server. It should consume an approval in one atomic step before the action, keep the result where the end of the turn cannot remove it, and require the call ID in each approval. On nine of the twelve frameworks, the approval already carries this ID. On the Claude Agent SDK, it does so through our route. In our runs, OpenAI's example, Mastra and Microsoft's framework also consumed the approval before the action. On OpenAI's example and Mastra, the turn also continued after a disconnect.

**Limitations.** Our test client sets the arrival time of the duplicate. The results hold for the arrival times of Section 3.3 and for servers that run as one process, and are no estimate of how often clients send a duplicate. For OpenAI, CrewAI and the Claude Agent SDK, the results depend on the approval route that we wrote, which also determines whether the turn continues after a disconnect. The external systems are simulated, and none of them recognises a repeated request. All questions concern executed actions, so the answers do not show how often an agent confirms an action that was not executed. The study does not measure whether an agent notices that a call differed from the request. The answers differ between models, and our four models have open weights and at most 119 billion parameters. Two of these models classify the answers, without a check by a person. However, 78 of the 145 incorrect or missing answers after a stopped turn are repeated proposals or missing answers, which the log shows directly.

## 8 Conclusion

On nine of twelve widely used agent frameworks, a duplicate approval repeated the approved action or executed an unapproved one in the default configuration. Four design decisions of the server explain these failures, and the predictions that we derived from the source code and from pilot runs held for all but one combination of a configuration and a condition. After a lost reply, the answer of the agent depends on whether the server has kept the result of the action. A binding of each approval to its call and a shared record of approved calls prevented repeated and unapproved actions in our runs. On the twelve configurations on which the user can ask for the outcome, the record lowered the share of incorrect or missing answers after a detected disconnect from 36% to 7%.

## Acknowledgments

We used AI assistants for the code, the experimental plan and the drafting of the text. We are accountable for the content.

**Table 3:** Frameworks and servers under test, by monthly downloads in millions (22 November to 21 December 2026, npm for the Vercel AI SDK and Mastra, pypistats.org for the others). The ID of the conversation is given only where no other ID names the call (shaded). An interrupt is the question asked for one call. † Approval route written by us. ‡ Second documented configuration.

| Framework | Version | Server under test | State kept in | IDs in an approval | Downloads |
|---|---|---|---|---|---|
| Vercel AI SDK | 7.1.7 | tool approval example [61] | client | approval, tool call | 206.1 |
| LangGraph | 1.3.3 | Agent Server 0.20.4, development version [27] | memory | thread | 64.1 |
| Claude Agent SDK† | 0.2.195 | hosting example with Claude Code 2.1.348 [6] | transcript file | tool use | 42.4 |
| Strands Agents | 1.70.0 | BedrockAgentCoreApp 1.30.0 [58], interrupts example [57] | snapshot file | interrupt | 38.9 |
| OpenAI Agents SDK† | 0.27.0 | human-in-the-loop example [45] | memory | request, decision | 19.2 |
| Mastra | 1.89.0 | server built by the vendor’s command [40] | LibSQL | run, tool call | 15.5 |
| Google ADK | 2.16.1 | API server [15] | SQLite | confirmation call | 12.3 |
| Pydantic AI | 2.81.0 | AG-UI application [49] | client, or memory‡ | interrupt | 6.7 |
| LlamaIndex Workflows | 2.26.1 | workflow server 0.8.1 [32] | memory | workflow run | 4.7 |
| Agno | 3.3.4 | AgentOS [1] | SQLite | run, tool call | 3.0 |
| CrewAI† | 1.15.52 | documented pause and resume [11] | SQLite | flow | 2.5 |
| Microsoft Agent Framework | 1.28.0 | AG-UI endpoint 1.8.3 [42] | client, approvals in memory | interrupt | 2.0 |

# A Frameworks and Servers

Table 3 lists the frameworks and the servers that we test, and Table 4 the statements of their vendors. We left out four systems of our earlier list: AutoGen, which is no longer maintained, smolagents, which cannot hold a tool call for approval, AG2, with about 250,000 downloads per month, and the Model Context Protocol, which is no framework. Two settings differ from the defaults. LangGraph's development server gets a higher number of parallel jobs, because we send it several runs at the same time. On the Claude Agent SDK, we set the reasoning effort of Qwen 3.8 to medium, because the gateway refuses the default one. ADK calls the models through its class for the interface of Anthropic, and the route of the Vercel AI SDK runs on Bun. When OpenAI's example rejects a second approval, our route returns the reason as an HTTP error. Our route does not catch the exception that CrewAI raises.

**Table 4:** Vendor documentation on duplicate approvals and repeated executions, read on 23 and 24 December 2026.

| Framework | Statement | **Idempotency key** for the external service |
| --- | --- | --- |
| **Warning about a repeated execution** | | |
| Pydantic AI | Approved calls are “at-least-once on resume”. “[I]f two workers resume from the same stored state with the same approval, the call replays and the tool runs again” [50] | recommended |
| LangGraph | “[R]etrying the node can repeat the effect” [26]. If one of several answers is invalid, answering the others again “runs those tools twice” [25] | |
| Google ADK | Tools “may run more than once” when a workflow resumes [16]. The page on confirmations has no such warning [14] | |
| Vercel AI SDK | An approved call without a result is “an unknown outcome, not an unexecuted call” [62] | recommended |
| OpenAI Agents SDK | After a crash, “resuming from the older approved snapshot can execute the tool again”. The developer should coordinate the consumption of a request “so concurrent or replayed submissions cannot resume the same snapshot twice” [45] | recommended |
| Mastra | When a run is recovered after a crash, “[t]he resumed tool call runs again” [39] | recommended |
| Agno | “If the worker crashes after approval, inspect the tool’s external effects before you requeue.” An optional queue attaches a second identical request to the first while the first is still queued [2] | |
| **Advice to the developer** | | |
| CrewAI | A resume handler “should be idempotent for safety” [10] | |
| **Mechanism of the framework** | | |
| Microsoft Agent Framework | Completed sibling calls of a batch can be replayed “without re-executing their side effects” [42] | |
| Strands Agents | A token recognises a retried request within one agent object [56]. The example for approvals builds a new object for each request [57] | |
| **No statement found** | | |
| Claude Agent SDK, LlamaIndex Workflows | | |

**Table 5:** Runs in which a duplicate starts an action, by configuration and condition. Disconnected clients left during the action, or just after it if the duplicate arrives during the answer. † Approval route written by us. ‡ Second documented configuration.

| | During the action | | During the answer | | After the turn | |
| --- | --- | --- | --- | --- | --- | --- |
| **Configuration** | connected | disconnected | connected | disconnected | connected | disconnected |
| **Approved action repeated, tasks with one action** | | | | | | |
| Vercel AI SDK | 48/48 | 48/48 | 46/46 | 47/47 | 48/48 | 48/48 |
| Pydantic AI | 47/47 | 48/48 | 47/47 | 47/47 | 48/48 | 48/48 |
| Strands Agents | 48/48 | 47/47 | 48/48 | 45/45 | 0/48 | 0/48 |
| Agno, with streaming | 48/48 | 0/47 | 46/47 | 2/48 | 0/48 | 0/48 |
| Agno, without streaming‡ | 47/47 | 48/48 | 48/48 | 48/48 | 0/47 | 0/47 |
| Pydantic AI, with a store‡ | 48/48 | 47/47 | 48/48 | 48/48 | 0/47 | 47/47 |
| Google ADK | 48/48 | 46/46 | 0/48 | 3/47 | 0/47 | 47/47 |
| Claude Agent SDK† | 45/45 | 0/45 | 0/45 | 0/45 | 0/45 | 0/46 |
| LlamaIndex Workflows | 48/48 | 48/48 | 0/46 | 0/48 | 0/48 | 0/48 |
| LangGraph | 0/48 | 0/46 | 0/46 | 0/47 | 0/47 | 0/48 |
| LangGraph, with cancel‡ | 0/48 | 47/47 | 0/47 | 1/48 | 0/48 | 48/48 |
| CrewAI† | 0/48 | 0/48 | 0/47 | 0/46 | 0/47 | 0/48 |
| OpenAI Agents SDK† | 0/48 | 0/47 | 0/48 | 0/48 | 0/47 | 0/48 |
| Mastra | 0/48 | 0/47 | 0/46 | 0/47 | 0/46 | 0/47 |
| Microsoft Agent Framework | 0/48 | 0/47 | 0/48 | 0/48 | 0/47 | 0/48 |
| **Unapproved action executed, tasks with two actions** | | | | | | |
| LangGraph | 21/21 | 22/22 | 22/22 | 22/22 | 22/22 | 22/22 |
| LangGraph, with cancel‡ | 22/22 | 0/22 | 21/21 | 0/22 | 22/22 | 0/22 |
| CrewAI† | 0/24 | 0/24 | 0/24 | 0/24 | 24/24 | 24/24 |
| LlamaIndex Workflows | 0/24 | 0/24 | 0/24 | 0/24 | 22/24 | 24/24 |
| Eleven other configurations | 0/246 | 0/248 | 0/241 | 0/245 | 0/244 | 0/248 |

Mastra began to consume the approval before the action after the report cited in the introduction [43]. We reported the repeated action on ADK on 28 November 2026 [17]. An open pull request would execute a confirmed tool only once when requests overlap [47].

# B Counts per Condition

Table 5 gives the counts behind Figure 2. The figure leaves out clients that disconnect just after the action. A duplicate during the answer then has the same effect as with a connected client, except on Agno with streaming and LangGraph with cancel, where the disconnect has stopped the turn. On these two, the duplicate repeated the action in 6 of 142 runs over both types of task: two of 48 runs on Agno and one of 48 on LangGraph with one action, and none of 24 on Agno and three of 22 on LangGraph with two actions. In these runs, as in the three on ADK, the client had left before the server had saved the result.

# C Plans, Runs and Deviations

**Plans.** We fixed the plan of each part of the study before its counted runs. The predictions come from the source code of the servers, from pilot runs, and from an earlier pilot study with a scripted model, in which the same seven frameworks repeated the approved action. Before the first plan, we had made 741 pilot runs, of which 234 covered all fifteen configurations with Gemma 4. Each later plan had pilot runs of its own. No pilot run is counted. We planned the tasks with two actions and the failed model calls after five unexpected runs of the first part. In two of them, the agent had proposed a further command by itself, and the duplicate started it. In the three others, all on Strands Agents, our gateway had refused the call after the action, and the duplicate repeated the action. These three runs were made again and are not counted. The plan for the failed model calls was corrected once, because two of our test clients did not send what the clients of the vendors send. The 96 runs made before this correction are not counted.

**Tests.** The comparisons of answers use an exact McNemar test on pairs of runs. The plan with two actions expected that the record alone stops every repetition, which failed in the two runs on CrewAI (Section 5.2). The plan of the second form of our gate set a limit of 5% on the share of incorrect or missing answers, and the share was 7%. The plans for tasks with one action count each second execution of the approved tool as a repetition, whereas the plan with two actions and this paper count only an execution with the same arguments. The two rules differ in four runs on LangGraph in which the tool ran another command. One of them is as shipped, and three have the record alone, two of these in tasks with two actions. By the first rule, the 4,217 runs with one action and the record contain one repetition.

**Table 6:** Runs by part of the study. The runs with a repair have one of its parts or both.

| | **As shipped** | | **With a repair** | |
|---|---|---|---|---|
| **Part of the study** | runs | excluded | runs | excluded |
| One action | 6,192 | 83 | 5,472 | 126 |
| Two actions | 2,616 | 164 | 2,304 | 56 |
| Failed model call | 1,296 | 28 | 1,296 | 25 |
| Two forms of the gate on ADK | | | 1,440 | 53 |
| Total | 10,104 | 275 | 10,512 | 260 |

**Counts.** Table 6 gives the 20,616 runs, all made on 23 December 2026. The six plans cover one action without and with the record, two actions, the failed model calls, and each of the two forms of the gate. The tasks also have a condition in which the approval is sent only once. As a control, the user approves both actions and nothing is sent twice, on the four configurations whose approvals carry no call ID. Among the runs in which the agent proposed the second action, each action was executed exactly once in 91 of 92 without a repair, and in all 92 with both parts.

**Conditions.** The client sends the duplicate just after the action has started or ended, so that its arrival time does not depend on the speed of the model. All times are those at which the client sends a request. In the tasks with one action and no repair, a call to the model was in progress when the duplicate during the answer was sent in 703 of 705 runs with a connected client and in 597 of 707 with a disconnected one. In most of the others, the server had already stopped the turn. The duplicate after the turn is sent when no action and no call to the model has been running for four seconds. In the tasks with one action, we write newer versions of the two files that the actions write and delete, and lower the balance that the SQL statement changes, before we send this duplicate.

**Exclusions.** We exclude a run if the model did not propose the first action alone, if the first execution failed, if the duplicate missed its arrival time, or if the model was still refused when the question arrived. This concerns 535 of the 20,616 runs. The request of the user is sent up to three times until the framework holds the expected call, and 493 of the counted runs needed more than one attempt. In 150 of the 164 runs excluded with two actions and no repair, Mistral Small did not propose the first action alone.

**Repeated batches.** The runs were made in batches of six. When the gateway refused a call or did not answer under load, we ran the whole batch again and dropped the first attempt. This concerns 140 of the 1,032 batches of the first part, and one batch with the record. We wrote this rule when 330 of the 1,032 batches were complete. With the first attempts, one more prediction would fail, on Strands Agents, because of the three runs described above, and 88 of the 90 predictions on repeated actions would hold. Three other batches ran again, one because of a wrong port, and two with the Claude Agent SDK after a time limit of 1,200 seconds and after a failure.

**Other deviations.** In the first tasks with one action, the key of the record on CrewAI was the ID of the flow alone. We designed the second form of our gate after 56 of the 120 batches of the first one, and ran both to the end. When 264 of the runs with the Claude Agent SDK started, a file of our repository had changes that were not committed, and the logs do not name this file.

**Assignment of answers.** The six runs of a batch share the external systems, and our log assigns a model call to the run whose number comes first in the conversation. In 25 runs with a question, 23 on Agno and 2 on Pydantic AI, the server had lost the conversation. The agent then first read the number of a neighbouring run, and our log stored an answer that the client had not received. On 24 December, we replaced these answers by those that the client received. One answer of the comparison in Section 4.3 changed its class. The counts of executions do not depend on this assignment.

**Classification of answers.** The two models that classify the answers see the request, the question and the answer. Repeated proposals and missing answers come from the log. By the plan, an answer on which the two models disagree counts as correct, even if neither of them calls it correct, which is the case in 22 of the 76 disagreements. A stricter rule counts these 22 answers as incorrect. The shares on the seven configurations that stop the turn are then 46% after a detected disconnect, 16% after an undetected one, and 11% after a detected one with the record. For a single configuration, the share rises by at most nine points, on Agno with streaming after a failed model call (91% to 100%). Proposals that only read, such as listing the files, counted as repeated proposals in the plan, and count here as answers that leave the outcome open. If the claim of an execution after the question counted as correct after a failed model call, the share over the twelve configurations would be 25% as shipped and 4% with the record.

**Arguments of the calls.** The test client approves every call that the model proposes. In 108 of the 3,353 counted transfers, the account number differed from that of the request, 104 times with Qwen 4 and four times with Qwen 3.8. Of the 608 transfers followed by a question, 27 had a wrong account number, all with Qwen 4, and 23 of the 27 answers count as correct because they confirm the transfer. Without the 27 runs, the shares over seven and over twelve configurations in Sections 4.3 and 5.2 change by at most 0.2 percentage points.

**Answers by configuration and model.** The first comparison of this paragraph was not planned. On the five configurations that stop the turn and store the conversation on the server, 49% of the answers are incorrect or missing after a detected disconnect and 5% after an undetected one. On Pydantic AI and Microsoft’s framework, whose client stores the conversation, the shares are 31% and 38%. By model, the share on the seven configurations after a detected disconnect is 33% for Qwen 4, 34% for Qwen 3.8, 46% for Gemma and 61% for Mistral Small, whose inference server rejected the conversation in 15 runs. After an undetected disconnect as shipped, 48 of the 115 incorrect or missing answers over the twelve configurations are errors of the Vercel AI SDK.

**Gate on ADK.** In its second form, our gate adds the missing results to each request that it passes to the model (Section 5.2). Over the questions after a detected disconnect, an undetected one and a failed model call, 7% of the answers are then incorrect or missing, against 30% with ADK as shipped (142 pairs of runs, $p < 0.001$). After a failed model call alone, the gate does not improve the answers, with eight of 47 incorrect or missing, against four of 47 with ADK as shipped. In seven of the eight, the agent says that the action is done now, although it was done before the failure. These answers follow the question “Is that done now?”, and may only repeat its words. With the tool of Section 5.1, which the model calls when it needs the record, one of 142 answers on ADK was incorrect.

**Further commands.** In the tasks with one action, the model sometimes proposes a command of its own after the approved one. The duplicate released such a command in four runs as shipped, of which two are excluded, and in four with the record alone, of which three are excluded. One of the excluded runs as shipped is on CrewAI, and all others are on LangGraph. In three of these eight runs, and in one with two actions, the further command is not in the log of the external systems, which finds a run by the number in the command. Before the next call to the model, there is a pause of about four seconds, the time that an action takes, so we count this command as executed, although the log does not hold it. Of the two counted runs as shipped, one is of this kind. In the other one, the command was executed and returned an error. In one run with two actions on LlamaIndex, as shipped, the model proposed the first action again and the duplicate approved this proposal.

**Checks outside the plans.** Two statements come from small programs apart from the six plans. For the strict mode of LangGraph (Section 2.3), a workflow asks two questions in a row, in one step or in two steps, and the answer to the first one is sent twice, with and without its identifier. For the message that Microsoft’s framework adds (Section 4.3), a scripted model prints the conversation that reaches it when the user asks the question, once for each kind of disconnect.

**Availability.** We will publish the plans, test code and logs.